\documentclass[letterpaper]{article}
\usepackage{aaai2027}
\usepackage[hyphens]{url} % fixed
\usepackage{graphicx} % fixed
\usepackage{natbib} % fixed
\usepackage{caption} % fixed
\usepackage{amsmath,amssymb}
\usepackage{booktabs}
\usepackage{multirow}
\usepackage{pgfplots}
\pgfplotsset{compat=1.17}
\usepgfplotslibrary{groupplots}

\copyrighttext{Accepted at the AAAI 2027 Workshop on Foundation Models and Generative AI for Finance (FinFM), Montr\'eal, February 2027, under the title ``Beyond the Final IC: Recording and Benchmarking the Process of LLM Alpha Mining with a Typed Research API''; for anonymous review the submission did not name QBX and called it a typed research API. Author-prepared preprint.}

\newcommand{\free}{\textsc{Free}}
\newcommand{\typed}{QBX}
\newcommand{\ridge}{\textsc{Ridge14}}

\title{Beyond the Final IC: Recording and Benchmarking\\
the Process of LLM Alpha Mining with QBX}
\author{Yichong Bai\textsuperscript{\rm 1},
Qi Wang\textsuperscript{\rm 2},
Zheng Xing\textsuperscript{\rm 3},
Xi Mao\textsuperscript{\rm 1}}
\affiliations{
\textsuperscript{\rm 1}Independent Researcher, Hong Kong, China\\
\textsuperscript{\rm 2}School of Computer Science, Peking University, Beijing, China\\
\textsuperscript{\rm 3}Independent Researcher, Beijing, China\\
byc@pku.org.cn, qi\_wang26@stu.pku.edu.cn, 2021212624@bupt.cn, cici.xi.mao@gmail.com}

\begin{document}
\maketitle

\begin{abstract}
Benchmarks of LLM alpha mining score one dimension: the quality of the signal
an agent ends with. How the agent got there is rarely recorded: what it
tried, what failed and why, what it cost, how much was repeated, how the
winner was chosen, and whether the winner can be executed again. An agent
that writes free-form code leaves programs, which can be archived but not
compared or checked without running them. We raise the dimension of the
evaluation. QBX, a typed research API, makes every mining step a validated,
content-addressed record, and a staged referee adds frozen nominations, an
independent confirmation stage and separate tests on later dates and on
unseen stocks. On this record we define a benchmark of eleven measures in
three groups: process, integrity and outcome. We run it on Chinese A-share
limit-order-book data with a QBX arm and a free-form Python control at a
matched budget of 180,000 weighted tokens per run: 16 runs, 2,086 candidates
and twelve non-adaptive reference models. We detect no difference in quality
(QBX minus free-form, unseen-stock rank IC: $+0.0035$, 95\% interval
$[-0.0023,+0.0102]$; no equivalence is claimed), and QBX is
cheaper (62\% less CPU, 37\% fewer tokens per distinct prediction). The other dimensions show what a
final score hides. The harness rejected 37 free-form candidates whose
predictions depended on other rows, and three nominated free-form models
failed replay; the QBX arm has neither. Boosted-tree models are 15\% of QBX
candidates but 7 of 8 final nominations, up from 3 of 8 at a quarter of the
budget, while unseen-stock IC stays flat. Gains over a fixed ridge hold on
the research stocks later in time ($+0.012$ IC) and not on unseen stocks.
The QBX record does not find better signals or prevent this overfitting;
it reaches signals of indistinguishable quality for less compute, in a form
that can be verified, and it shows where the search concentrates while the
gains fail to transfer. We report rank IC before costs and
make no claim of tradable alpha.
\end{abstract}

\section{Introduction}

Agents built on large language models (LLMs) now write factors, fit models and
propose strategies with little human input
\citep{li2025rdagent,tang2025alphaagent,qian2026quantarena}. Whether the
resulting numbers mean anything is a separate question. A recent audit of 164
papers on LLMs in finance found that look-ahead bias is acknowledged in about
a quarter of them and survivorship bias in almost none, and that practitioners
name the lack of evaluation tools as the main obstacle
\citep{kong2026bias}. Long-horizon re-evaluations report that the advantage
of LLM trading strategies shrinks once the universe and the period are widened
\citep{li2025finsaber}, and a look-ahead-free benchmark finds no significant
alpha and a seed-to-seed spread of the same order as the gap between models
\citep{wang2026rtabench}.

A second source of fragility has received less attention in finance. An agent
is evaluated through a \emph{harness}: the tools it may call, the form its
proposals must take, the feedback it receives and the budget it may spend. In
general agent evaluation the harness is known to move results as much as the
model does \citep{kapoor2024agents,zhang2026harness}. Financial agent
benchmarks each fix one harness, so their leaderboards cannot say how much of
a score belongs to the model, to the interface, or to an unequal research
budget.

A third gap is our subject. Benchmarks of alpha mining, the search for
functions of market data that rank future returns
\citep{yu2023alphagen,tang2025alphaagent,li2025rdagent}, score one
dimension: the quality of the signal the agent ends with. The search that
produced it is rarely recorded: what was tried, what failed and why, what it
cost, how much of it repeated earlier work, how the winner was chosen, and
whether the winner can be executed again. One reason is practical. An agent
that writes free-form code leaves programs, and a program can be archived and
hashed but not compared, classified or checked without running it.

This paper raises the dimension of the evaluation. We restrict the agent to
QBX \citep{bai2026qbx}, a \emph{typed research API} in which every proposal is a specification that is
validated, fitted once and stored under a content address. Mining then leaves
a structured record, one row per step. A staged referee adds the remaining
facts: nominations frozen at three budgets, an independent confirmation
decision, and scores on later dates and on stocks that no stage has used. On
this record we define a benchmark of eleven measures in three groups
(Table~\ref{tab:scorecard}): \emph{process} (cost, validity, novelty, search
profile, budget response), \emph{integrity} (replay, dependability, selection
gap) and \emph{outcome} (time transfer, stock transfer, value over
non-adaptive references).

Recording through QBX is only useful if the restriction does not
cripple the agent. We therefore run a control. A second arm, \free{}, writes
arbitrary Python under the same LLM, training rows, feature panel, referee
and budget of 180,000 weighted tokens per run, with failed and invalid
attempts charged. The task is short-horizon return ranking from Chinese
A-share limit-order-book data. The study covers 16 runs, 328 model calls,
2,086 candidates and twelve fixed, pre-specified models scored on the same
samples as non-adaptive references.

\begin{table}[t]
\centering
\small
\setlength{\tabcolsep}{3pt}
\begin{tabular}{@{}lrr@{}}
\toprule
 & \free{} & \typed{} \\
\midrule
\multicolumn{3}{@{}l}{\emph{Process: cost, validity, novelty, profile, budget response}} \\
CPU-seconds, all runs & 2,954 & 1,108 \\
Tokens per distinct prediction & 3,132 & 1,982 \\
Valid submissions & 87\% & 94\% \\
Distinct rankings found & 221 & 246 \\
Model family readable & no & yes \\
New-stock IC, 45k$\to$180k & .0878$\to$.0849 & .0879$\to$.0876 \\
\midrule
\multicolumn{3}{@{}l}{\emph{Integrity: replay, dependability, selection gap}} \\
Nominations failing replay & 3 of 19 & 0 of 17 \\
SD of new-stock IC over runs & .0060 & .0029 \\
Gain, dev.$\to$new stocks & .0227$\to$.0001 & .0220$\to$.0036 \\
\midrule
\multicolumn{3}{@{}l}{\emph{Outcome: time transfer, stock transfer, non-adaptive}} \\
Same-stock IC, later period & .0921 & .0933 \\
New-stock IC (primary) & .0843 & .0877 \\
Best fixed reference, new stocks & \multicolumn{2}{c}{.0886} \\
\bottomrule
\end{tabular}
\caption{The benchmark's eleven measures and their values for the two arms at
180,000 weighted tokens per run, eight runs per arm; cost has two rows.
``Gain'' is over the fixed ridge baseline. An outcome-only benchmark reports
the last group, usually its first row.}
\label{tab:scorecard}
\end{table}

\paragraph{What the benchmark shows.}
(i) \emph{No cost in quality is detected.} On the pre-specified endpoint,
QBX minus free-form is $+0.0035$ in unseen-stock rank IC with a 95\%
interval of $[-0.0023,+0.0102]$, which does not establish equivalence.
(ii) \emph{QBX is cheaper}: 62\% less CPU and 37\% fewer
weighted tokens per distinct prediction, or 10\% fewer per distinct ranking.
The store, earlier rejection and cheaper fits each account for part of the
CPU saving (Appendix~\ref{app:cost}).
(iii) \emph{The record exposes integrity problems that a final score hides.}
The harness rejected 37 free-form candidates whose predictions depended on
other rows, three nominated free-form models failed replay, and three
free-form runs ended below the baseline. The QBX arm has none of the three.
(iv) \emph{It shows where the search goes.} Boosted-tree models are 15\% of
QBX candidates but 7 of the 8 final nominations, up from 3 of 8 at a
quarter of the budget, while unseen-stock IC stays flat.
(v) \emph{The outcome depends on where it is measured.} Both arms beat a
fixed ridge on the research stocks in a later period ($+0.012$ IC); neither
does on unseen stocks, where one pre-specified non-adaptive model scores
above both.

The case for mining through QBX's typed record is therefore a case about
evidence: signals of indistinguishable quality, for less compute, found in
a way that can be read, re-executed and diagnosed. We do not show that it finds better signals
or that it prevents overfitting (Section~\ref{sec:discussion}).

\paragraph{Contributions.}
First, a recording layer for agentic alpha mining: QBX, a typed API whose records
carry the content of every candidate, and a staged referee with matched
budgets, complete attempt accounting, frozen nominations, a confirmation
stage and a replay audit. Second, a benchmark of eleven process, integrity
and outcome measures defined on that record. Third, a benchmark study: to
our knowledge the first budget-matched comparison of a typed interface (QBX) and a free-form
interface for LLM alpha mining on real limit-order-book data, scored beside
a fixed ablation table. The benchmark is the contribution; the interface
comparison is its first use and the control that shows what the recording
restriction costs. The study is confirmatory: it follows three earlier
rounds on disjoint stocks and periods, which we report.

\paragraph{What we do not claim.}
We measure ranking skill before costs on 10-second bars, over a 30-second
return that starts 10 seconds after the decision, on fourteen
large stocks chosen by hand. Under the standard of \citet{kong2026bias} this
supports a proof-of-concept reading only. Our claims concern the interface and
the protocol, not deployable alpha; a completed bias checklist is in
Appendix~\ref{app:checklist}.

\section{Related Work}

\paragraph{Benchmarks for agentic quant research.}
Table~\ref{tab:related} lists the closest public benchmarks as their papers
document them. Quant-Arena gives a model five research evaluations and scores
one frozen strategy once on a sealed year \citep{qian2026quantarena}.
OpenFinGym hides labels behind a host-side verifier
\citep{zhang2026openfingym}. OpenPM and CLQT evaluate portfolio-management
agents with point-in-time gates and hash-based audit trails
\citep{cai2026openpm,qu2026clqt}. \citet{gencay2026honest} keeps a complete
trial ledger and applies the deflated Sharpe ratio
\citep{bailey2014deflated}. Trading benchmarks such as StockBench,
InvestorBench, LiveTradeBench and KTD-Fin score decisions, not research
\citep{chen2025stockbench,li2024investorbench,yu2025livetradebench,zhu2026ktdfin}.
Each fixes one interface and reports outcome scores; some add a trial ledger
or an audit trail. To our knowledge none records candidates in a typed form
that supports process measures, compares interfaces at a matched token
budget, or scores a non-adaptive ablation table beside the agent.

\paragraph{QBX.}
QBX \citep{bai2026qbx} is a quantitative research system built on typed
admission: a research step is a specification that is checked before it runs
and stored under a content address once it has. Its compiler paper introduces
the typed alpha language and measures what admission does to validity on
daily panels: 26.8\% of free strings, 36.4\% of strings under a grammar and
97.7\% of typed programs evaluate. That paper has no matched free-form agent
and no out-of-sample transfer. This study uses the model-research API of
QBX, which applies the same admission to model fitting on order-book
features, and supplies both.

\begin{table}[t]
\centering
\small
\setlength{\tabcolsep}{3pt}
\begin{tabular}{@{}p{1.75cm}p{2.5cm}p{2.55cm}c@{}}
\toprule
Benchmark & Selection control & Held-out design & Runs \\
\midrule
Quant-Arena & 5 evaluations, one frozen strategy & sealed year, scored once & 1 \\
OpenFinGym & rate-limited verifier & hidden labels & 1--3 \\
rta-bench-1 & not reported & post-cutoff periods & 3 \\
Gen\c{c}ay & full trial ledger, deflated Sharpe & separate evaluation period & 5 \\
CLQT & configurations counted & point-in-time replay & 5 \\
OpenPM & prompts disclosed & one frozen window & 3 \\
\midrule
This study & tokens and CPU with failures charged; frozen nominations; confirmation gate &
later period and unseen stocks, opened once & 8 \\
\bottomrule
\end{tabular}
\caption{Closest benchmarks, as documented in their papers
\citep{qian2026quantarena,zhang2026openfingym,wang2026rtabench,gencay2026honest,qu2026clqt,cai2026openpm}.
``Runs'' is the number of repeated runs per configuration.}
\label{tab:related}
\end{table}

\paragraph{Evaluation validity.}
\citet{kong2026bias} name five biases (look-ahead, survivorship, narrative,
objective and cost) and ask authors to attach a completed checklist. Work on
forecasting finds that architectures that lead generic benchmarks often lose
to simple baselines on financial series
\citep{salykaufmann2026futures,lee2026finverse,wan2026collapse}. Selecting
a model on a validation set and reporting the same set overstates performance
\citep{cawley2010overfitting}, and adaptive reuse of a holdout erodes its
validity \citep{dwork2015adaptive}; our frozen nominations and single-use
confirmation and test stages follow from these two results.

\paragraph{Harness effects.}
\citet{kapoor2024agents} show that agent benchmarks which ignore cost reward
expensive scaffolds, and \citet{zhang2026harness} argue that agents cannot be
compared without disclosing the harness. We apply this to financial research
agents, with the interface as the treatment and cost as an outcome.

\paragraph{Order-book signals.}
The feature families we expose follow the literature on order-flow imbalance
\citep{cont2014ofi,xu2019mlofi,kolm2023deepofi}; training on a pool of stocks
and testing on others follows \citet{sirignano2019universal}. Deep models and
generative benchmarks for order books are studied in
\citet{zhang2019deeplob} and \citet{nagy2025lobbench}. Agentic model
composition at the same 10-second frequency is studied in
\citet{bao2026mosaic}.

\section{Protocol}

\subsection{Task and Data}

Each row is one decision on a 10-second bar of one stock. Bars are built from
level-2 quote snapshots, which arrive about every three seconds, and from
trade-by-trade records; no bar is interpolated, and the lunch break, overnight
gaps and missing snapshots reset every rolling quantity. The label is the log
mid-price return in basis points from $t{+}10$\,s to $t{+}40$\,s,
$y_t = 10^4 \log(m_{t+40\mathrm{s}}/m_{t+10\mathrm{s}})$, and decisions are
taken every 40 seconds so that label intervals do not overlap. The bar is
thus 10 seconds, the execution delay 10 seconds and the return horizon 30
seconds. Inputs are 103 numeric columns computed from observations at or before $t$: queue imbalance
at five levels, microprice, spread, snapshot order-flow imbalance, signed
trade flow, trade count and size, past returns and volatility. Rows carry no
stock or time identifier.

Table~\ref{tab:splits} gives the stages. Eight stocks are used for research.
Two more enter only at confirmation and four more only at the final test.
All fourteen stocks and the whole period are disjoint from the three earlier
rounds (Section~\ref{sec:rounds}).

\begin{table}[t]
\centering
\small
\setlength{\tabcolsep}{3.5pt}
\begin{tabular}{@{}llrrl@{}}
\toprule
Stage & Dates & Days & Rows & Access \\
\midrule
Train & 2023-10 to 2024-04 & 133 & 160,000 & labels \\
Development & 2024-05 to 2024-06 & 38 & 60,000 & metrics \\
Confirmation & 2024-07 to 2024-09 & 63 & 215,993 & referee \\
Test, same & 2024-10 to 2024-12 & 59 & 162,454 & referee \\
Test, new & 2024-10 to 2024-12 & 59 & 80,986 & referee \\
\bottomrule
\end{tabular}
\caption{Stages of the confirmatory round. ``Access'' is what a research run
can obtain: training labels, development metrics, or nothing (the referee
alone reads the sample). Confirmation uses the eight
research stocks and two new ones; the final test uses the eight research
stocks and, separately, four new ones.}
\label{tab:splits}
\end{table}

\subsection{Two Interfaces}

Both arms use the same LLM (DeepSeek V4 Pro, temperature 0.6, reasoning mode
off), the same system prompt up to the interface section, and the same state
at each call: remaining budget, the best candidate so far, and the six most
recent outcomes (the \free{} arm also sees an excerpt of its best program). A reply may list up to eight explicit candidates, and every
one is evaluated and charged.

\paragraph{\free{}.} The agent submits Python source defining
\texttt{fit(X, y, columns, params, seed)} and a list of parameter settings.
NumPy, pandas, SciPy, scikit-learn, LightGBM and PyTorch are available. The
code runs in a restricted process that cannot read outside its directory. A
prediction function receives inputs only and must be row-independent,
deterministic and serializable. The agent may reuse a program it wrote earlier
with new settings.

\paragraph{\typed{}.} The agent submits specifications to the model-research
API of QBX \citep{bai2026qbx}; no user code is accepted. A specification names a model (ridge, gradient-boosted trees, a
residual blend of the two, or a fit-free formula), a feature list and bounded
hyperparameters. A feature is a column, a named bundle, or an expression over
a closed operator set (arithmetic, comparisons, \texttt{abs}, \texttt{log},
\texttt{tanh}, \texttt{if}, \texttt{clip}) applied per observation. The API
validates the specification, fits it once on training rows and stores the
result as immutable, content-addressed evidence; a repeated specification is
returned from the store.

A preflight test checked that the same formula produces identical metrics
through both interfaces, that the sandbox denies outside reads, and that the
confirmation rule rejects planted cases.

\subsection{The Record and the Budget}
\label{sec:record}

A run ends when its balance of 180,000 weighted tokens cannot cover another
call. Weighted tokens are input tokens plus three times output tokens, and
include the context, invalid replies and failed candidates. A second cap of
900 CPU-seconds per run never bound.

For every candidate in either arm the harness records the tokens charged, the
settings, the CPU time, the outcome or error, development metrics in three
chronological blocks, and a hash of the development predictions. A \typed{}
record also holds the candidate itself in two forms: the specification as
submitted, and a canonical form in which bundles are expanded to columns and
operands are ordered, so that two specifications with the same content
receive the same address. From it one can read the model family, every input
and every hyperparameter without executing anything. A \free{} record holds
source text, a parameter mapping whose keys the agent chose, and a serialized
object; what the program fits and whether its predictions are independent
across rows are known only by running it.

Because two different candidates can produce the same ranking, we report
three counts: submitted candidates, exactly distinct predictions, and
\emph{rank clusters}, obtained by greedily grouping candidates whose
within-stock-day prediction ranks correlate at 0.995 or more on development.

\subsection{Staged Referee}

\paragraph{Development.} After each batch the referee returns, for each
candidate, the mean daily rank-IC gain over the baseline, its value in three
chronological blocks, and a stability score: the mean gain minus half the
standard deviation of the three block means.

\paragraph{Nomination.} At 45,000, 90,000 and 180,000 weighted tokens, the
candidate with the highest positive stability score is nominated, and the
list of nominations with full receipts is frozen before any later stage
opens.

\paragraph{Confirmation.} A nomination is promoted only if, on the
confirmation period, its paired mean IC gain over the baseline is at least
0.002 with the two stock cohorts weighted equally; the gain is positive in
both cohorts and in each of three chronological blocks; the lower bound of a
one-sided circular block bootstrap \citep{politis1992circular} with five-day
blocks, 5,000 draws and tail probability $0.05/3$ exceeds zero; and the
pooled daily ICIR does not fall. Otherwise the run's policy is the fixed
baseline. There is no second nomination, and the decision is never returned
to the agent.

\paragraph{Test.} After confirmation decisions are frozen, each run's policy
is scored once on the test period, separately for the eight research stocks
(time transfer) and the four new stocks (stock transfer). Rejected
nominations are also scored, as a diagnostic that cannot change the policy.
A policy whose prediction fails is scored as the baseline and the failure is
recorded.

\subsection{Non-Adaptive References}

The common baseline, \ridge{}, is a ridge regression on fourteen fixed columns
with the training label clipped at $\pm 35$\,bps. Before any LLM call we fixed
eleven further specifications of the same ridge: three that add one feature
family (trade direction, deeper queues, snapshot order-flow imbalance) to the
fourteen columns, and a $2^3$ factorial over the same families on a ten-column
core. All twelve were fitted on training rows only. Their development scores
were given to both arms in the prompt, and they were scored on every later
sample exactly as agent policies were.

\subsection{Endpoints and Inference}

The metric is the Spearman rank IC within each stock and day, averaged so
that each market day has unit weight; ICIR is the mean of daily IC over its
sample standard deviation, not annualized. The primary endpoint, fixed before
the runs, is \typed{} minus \free{} in mean daily IC on the new-stock test
sample at 180,000 weighted tokens, over eight paired runs, with baseline
fallback included. Intervals come from a paired bootstrap that resamples
five-day blocks of common trading days and the eight run pairs together. Runs
estimate the randomness of the search; the stocks and days are one shared
market sample, so the intervals describe this market slice.

\section{Results}

We report the three groups of Table~\ref{tab:scorecard} in order.

\subsection{Process: Cost, Validity and Novelty}
\label{sec:cheaper}

\begin{table}[t]
\centering
\small
\begin{tabular}{@{}lrr@{}}
\toprule
 & \free{} & \typed{} \\
\midrule
Model calls & 151 & 177 \\
Weighted tokens (millions) & 1.375 & 1.377 \\
Candidates submitted & 916 & 1,170 \\
Valid candidates & 795 (87\%) & 1,105 (94\%) \\
Exactly distinct predictions & 439 & 695 \\
Rank clusters & 221 & 246 \\
Tokens per distinct prediction & 3,132 & 1,982 \\
Tokens per rank cluster & 6,222 & 5,599 \\
CPU-seconds, all runs & 2,954 & 1,108 \\
Median CPU-seconds per run & 313 & 141 \\
Served from the store & 0 & 409 \\
Nominations failing replay & 3 of 19 & 0 of 17 \\
\bottomrule
\end{tabular}
\caption{Cost and coverage over eight runs per arm. Both arms spent the same
token budget. Distinct predictions and rank clusters are counted within each
run and then summed.}
\label{tab:cost}
\end{table}

Both arms spent the same tokens by design (Table~\ref{tab:cost}), so a saving
shows up as more search for the same spend. \typed{} turned the budget into
28\% more candidates and 58\% more exactly distinct predictions, at 37\% fewer
tokens per distinct prediction and 62\% less CPU; 409 of its submissions
repeated an earlier specification and were answered from the store at no
compute cost. The CPU saving belongs to the whole harness, not to typing
alone. Refitting those 409 would have cost about 340 CPU-seconds, which
leaves a saving of 51\%; the rest comes from failures that stop before any
fit (\free{} spent 525 CPU-seconds on candidates that failed) and from
cheaper first fits (1.1 against 2.4 CPU-seconds per distinct prediction).
Both arms repeat themselves: 45\% of valid \free{} candidates and 37\% of
valid \typed{} ones reproduced an earlier prediction of the same run; the
\free{} repeats were refitted, at 772 CPU-seconds
(Appendix~\ref{app:cost}).

The record says why candidates failed, and the two arms fail differently. All
65 \typed{} failures happened before any fit: 55 specifications were rejected
by the validator (an unknown feature bundle, an expression of the wrong
arity, a feature program over the size limit) and 10 replies were malformed.
Of the 121 \free{} failures, 37 were programs whose predictions depended on
other rows of the evaluation batch, 33 sat in ten batches whose process
ended on a kill signal before writing a result, 27 raised a memory error, 16
were malformed replies and 8 were other exceptions. The first class breaks
the task's row-independence contract, which a QBX specification cannot
break; the check does not show that any such program used future
information.

The advantage in novelty is smaller than the advantage in throughput.
\typed{} produced 11\% more rank clusters, a 10\% saving in tokens per
cluster, so much of what QBX makes cheap is variation that
does not change the ranking. Novelty also slows with budget in both arms: the
first 45,000 tokens of the runs found 94 (\free{}) and 107 (\typed{}) rank
clusters, and the remaining 135,000 found 127 and 139. No run reached 100
rank clusters; the range was 7 to 50.

\subsection{Process: What the Agents Tried}
\label{sec:profile}

\begin{table}[t]
\centering
\small
\setlength{\tabcolsep}{2.6pt}
\begin{tabular}{@{}lrrrrc@{}}
\toprule
 & & From & CPU-s & Dev. & Nominated \\
Family & Candidates & store & per fit & gain & 45/90/180k \\
\midrule
Ridge & 792 (68\%) & 316 & 0.2 & .0134 & 3 / 2 / 1 \\
Boosted trees & 177 (15\%) & 50 & 3.5 & .0196 & 3 / 5 / 7 \\
Ridge + trees & 136 (12\%) & 43 & 2.5 & .0178 & 2 / 1 / 0 \\
Rejected & 65 (6\%) & -- & 0 & -- & -- \\
\midrule
\free{} & 916 & 0 & -- & -- & 8 / 8 / 8 \\
\bottomrule
\end{tabular}
\caption{Search profile of the \typed{} arm, read from the record without
executing anything. ``Dev.\ gain'' is the mean development IC gain over
\ridge{} of valid candidates; ``Ridge + trees'' is the residual blend; the
last column counts the eight runs' nominations at each budget. The \free{}
record names no family.}
\label{tab:profile}
\end{table}

Table~\ref{tab:profile} is a measure that exists only because candidates are
typed. Two thirds of \typed{} candidates are ridge specifications, which are
cheap and are most often repeats. Boosted trees are 15\% of candidates,
cost about sixteen times as much to fit, and earn the highest development
gain. The nominations follow that gain: pure tree models are 3 of 8
nominations at 45,000 tokens, 5 of 8 at 90,000 and 7 of 8 at 180,000, while
ridge falls from 3 to 1 and the blend from 2 to 0. No agent used the
fit-free formula model. The mix of what agents propose barely moves with
budget (trees are 14\% to 17\% of candidates in each budget segment); what
changes is which candidate the development score selects. For the \free{} arm
the same table cannot be read from the record. A text search of its 135
submitted programs finds a tree library in 28, but which program a candidate
executed, and with what inputs, requires reading or running the source.

\subsection{Integrity: Dependability and Replay}
\label{sec:better}

\begin{figure*}[t]
\centering
\begin{tikzpicture}
\begin{groupplot}[
  group style={group size=3 by 1, horizontal sep=1.7cm},
  width=5.6cm, height=4.4cm,
  tick label style={font=\footnotesize},
  label style={font=\footnotesize},
  title style={font=\footnotesize, yshift=-3pt},
  legend style={font=\scriptsize, draw=none, fill=none},
  yticklabel style={/pgf/number format/fixed, /pgf/number format/precision=3},
  scaled y ticks=false,
]
% (a) budget
\nextgroupplot[
  title={(a) New-stock IC by budget},
  xlabel={Weighted tokens (thousands)}, ylabel={Mean daily rank IC},
  xtick={45,90,180}, ymin=0.0825, ymax=0.0915, xmin=30, xmax=195,
  legend pos=north east, legend columns=2,
]
\addplot[black, mark=*, mark size=1.6pt, thick] coordinates {(45,0.08790) (90,0.08693) (180,0.08763)};
\addlegendentry{\typed{}}
\addplot[black!55, mark=square*, mark size=1.6pt, thick, densely dashed] coordinates {(45,0.08775) (90,0.08740) (180,0.08493)};
\addlegendentry{\free{}}
\addplot[black!45, thin] coordinates {(30,0.08411) (195,0.08411)};
\addplot[black!45, thin, dotted] coordinates {(30,0.08856) (195,0.08856)};
\node[font=\scriptsize, anchor=north west] at (axis cs:30,0.08411) {\ridge{}};
\node[font=\scriptsize, anchor=south west] at (axis cs:30,0.08856) {\ridge{}+OFI};
% (b) per run
\nextgroupplot[
  title={(b) New-stock IC per run, 180k},
  xtick={1,2}, xticklabels={\free{},\typed{}}, xmin=0.4, xmax=2.6,
  ymin=0.072, ymax=0.094,
]
\addplot[only marks, mark=o, mark size=2pt, black!60] coordinates {
 (0.86,0.08947) (1.00,0.07414) (0.93,0.08411) (1.07,0.08411) (1.00,0.08069) (1.14,0.09089) (0.90,0.07962) (1.00,0.09100)};
\addplot[only marks, mark=*, mark size=2pt, black] coordinates {
 (1.90,0.08626) (2.00,0.09216) (2.10,0.08563) (1.95,0.08411) (2.05,0.08964) (2.00,0.09071) (2.12,0.08800) (1.88,0.08539)};
\addplot[black!45, thin] coordinates {(0.4,0.08411) (2.6,0.08411)};
% (c) decay
\nextgroupplot[
  title={(c) Gain over \ridge{} by stage},
  ylabel={IC gain}, ybar, bar width=5pt,
  symbolic x coords={Dev,Confirm,Same,New}, xtick=data,
  xticklabels={Dev.,Confirm.,Same stocks,New stocks},
  x tick label style={font=\scriptsize, rotate=20, anchor=east},
  ymin=0, ymax=0.026, enlarge x limits=0.18,
  legend pos=north east,
]
\addplot[fill=black!25, draw=black!60] coordinates {(Dev,0.02273) (Confirm,0.00965) (Same,0.01180) (New,0.00014)};
\addlegendentry{\free{}}
\addplot[fill=black!80, draw=black] coordinates {(Dev,0.02199) (Confirm,0.00752) (Same,0.01299) (New,0.00362)};
\addlegendentry{\typed{}}
\end{groupplot}
\end{tikzpicture}
\caption{(a) Mean new-stock IC of the nominated models before the gate, at
the three pre-specified budgets; horizontal lines are two fixed references.
(b) New-stock IC of each run's final policy at 180,000 weighted tokens; the
line is \ridge{}. (c) Mean gain over \ridge{} of the 180,000-token
nominations on development and confirmation, and of the final policies on the
two test samples.}
\label{fig:main}
\end{figure*}
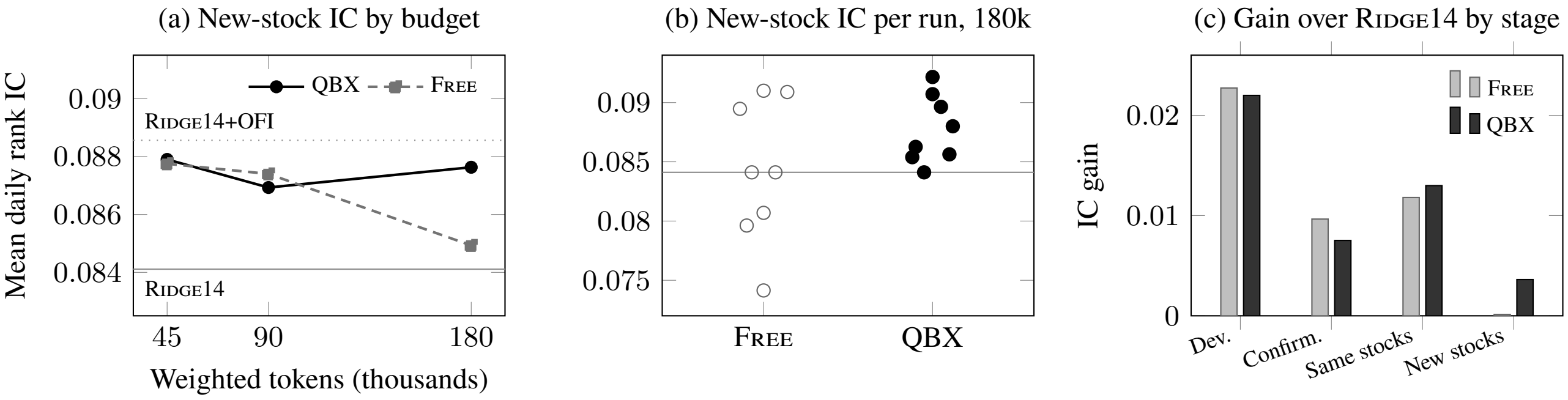

\paragraph{Run by run.}
The standard deviation of new-stock IC across runs is $0.0029$ for \typed{}
and $0.0060$ for \free{} (Figure~\ref{fig:main}b); on the research stocks it
is $0.0053$ against $0.0076$. Seven of eight \typed{} runs end above \ridge{}
on new stocks and none below. Three \free{} runs end above and three below;
the lowest ($0.0741$) is a promoted model that scores below the baseline it
replaced. The lowest IC over chronological blocks is $0.0818$ against
$0.0744$. With eight runs per arm these are descriptive observations: a
post-hoc permutation test of equal spread on the sixteen run values gives
$p=0.04$, and we rest no claim on it. The direction is what one would expect
if a closed specification language removes some ways for a run to go wrong.

\paragraph{Replay.}
Every nominated model was re-executed on the confirmation and test inputs
under the same check of row independence that rejected 37 \free{} candidates
on development. Three of the 19 distinct \free{} nominations, from three
runs, failed this check on at least one sample, one of them a final-budget
nomination; none of the 17 \typed{} nominations did. Following the
pre-specified rule, a failed policy is scored as the baseline. Restricting
the comparison to the seven run pairs in which both final models replay gives
$+0.0038$ on new stocks and $-0.0007$ on the research stocks, so the small
same-stock edge of \typed{} in Table~\ref{tab:diff} depends on how replay
failures are treated. This restriction is post hoc.

\subsection{Outcome: Does Recording Cost Quality?}
\label{sec:quality}

\begin{table}[t]
\centering
\small
\setlength{\tabcolsep}{3.2pt}
\begin{tabular}{@{}lcccccc@{}}
\toprule
 & \multicolumn{2}{c}{Same stocks} & \multicolumn{4}{c}{New stocks} \\
\cmidrule(lr){2-3}\cmidrule(l){4-7}
Policy & IC & ICIR & IC & ICIR & Worst & SD \\
\midrule
\ridge{} & .0803 & 2.51 & .0841 & 2.09 & .0798 & -- \\
\ridge{}+OFI & .0870 & -- & .0886 & 2.22 & -- & -- \\
\free{} & .0921 & 3.13 & .0843 & 2.12 & .0744 & .0060 \\
\typed{} & .0933 & 3.23 & .0877 & 2.16 & .0818 & .0029 \\
\bottomrule
\end{tabular}
\caption{Test results at 180,000 weighted tokens, after the confirmation
gate, averaged over eight runs per arm. ``Worst'' is the lowest IC over
chronological blocks; ``SD'' is the standard deviation of IC across runs.
\ridge{}+OFI is the best of the twelve fixed references on new stocks.}
\label{tab:main}
\end{table}

\begin{table}[t]
\centering
\small
\setlength{\tabcolsep}{2pt}
\newcommand{\ci}[2]{{\scriptsize$[#1,#2]$}}
\begin{tabular}{@{}lrlrl@{}}
\toprule
 & \multicolumn{2}{c}{Same stocks} & \multicolumn{2}{c}{New stocks} \\
\midrule
\typed{} $-$ \free{} & $+.0012$ & \ci{-.0025}{+.0060} & $+.0035$ & \ci{-.0023}{+.0102} \\
\quad before gate & $+.0010$ & \ci{-.0027}{+.0060} & $+.0027$ & \ci{-.0035}{+.0097} \\
\free{} $-$ ridge & $+.0118$ & \ci{+.0059}{+.0188} & $+.0001$ & \ci{-.0080}{+.0076} \\
\typed{} $-$ ridge & $+.0130$ & \ci{+.0076}{+.0192} & $+.0036$ & \ci{-.0024}{+.0100} \\
Gate, \free{} & $-.0014$ & \ci{-.0045}{.0000} & $-.0007$ & \ci{-.0028}{.0000} \\
Gate, \typed{} & $-.0012$ & \ci{-.0040}{.0000} & $+.0001$ & \ci{-.0013}{+.0019} \\
\bottomrule
\end{tabular}
\caption{Paired differences in mean daily rank IC with 95\% bootstrap
intervals. The first row, new stocks, is the pre-specified primary endpoint.
``Ridge'' is \ridge{}. ``Gate'' is the final policy minus the same run's nomination scored without
the gate.}
\label{tab:diff}
\end{table}

Table~\ref{tab:main} gives the policies and Table~\ref{tab:diff} the paired
differences. On the primary endpoint \typed{} leads \free{} by $0.0035$ IC
with an interval that includes zero; four of eight run pairs favour
\typed{}. The ICIR difference is $+0.03$ $[-0.22,+0.31]$. Without the gate
the difference is $+0.0027$, and on the research stocks later in time it is
$+0.0012$. By stock, \typed{} gains over \ridge{} on three of the four new
stocks and \free{} on two (Appendix~\ref{app:perrun}). We therefore detect neither a
cost nor a gain in out-of-sample quality from the QBX interface. We set no
non-inferiority margin in advance and claim no equivalence: the interval
excludes a loss larger than $0.0023$ IC, about 3\% of the baseline's IC, and
rests on four unseen stocks. The earlier rounds read the same way: the most expressive API-only arm had
an equal or higher point estimate in rounds 2 and 3, the fixed-column API arm
of round 3 a slightly lower one ($0.0764$ against $0.0776$), and no interval
excluded zero (Section~\ref{sec:rounds}).

\subsection{Outcome: Where the Gains Hold}
\label{sec:limits}

\paragraph{Time transfer, not stock transfer.}
Both arms improve on \ridge{} where the search could see related data and not
where it could not. On the research stocks in the later period the gain is
$+0.0118$ for \free{} and $+0.0130$ for \typed{}, with intervals clear of
zero, and both arms beat all twelve fixed references there (the best fixed
reference scores $0.0890$). On new stocks the gains are $+0.0001$ and
$+0.0036$ with intervals that include zero. Figure~\ref{fig:main}c shows the
whole path: a development gain of about $0.022$ shrinks to about $0.008$ to
$0.010$ at confirmation, holds at $0.012$ to $0.013$ on the same stocks
later, and nearly vanishes on new stocks.

The fixed references give the scale. Adding snapshot order-flow imbalance to
\ridge{}, a one-line change fixed before any LLM call, scores $0.0886$ on new
stocks, above both agent arms. That comparison picks the best of twelve
references after the fact; choosing instead by development IC selects the
full factorial model, which scores $0.0860$, between the arms
(Appendix~\ref{app:fixed}). Either way, 2,086 adaptively chosen candidates
did not beat a twelve-row ablation table on stocks outside the research set.

\paragraph{More budget does not help.}
More budget did not buy stock transfer (Figure~\ref{fig:main}a). Before the
gate, new-stock IC at 45,000, 90,000 and 180,000 weighted tokens is $0.0878$,
$0.0874$, $0.0849$ for \free{} and $0.0879$, $0.0869$, $0.0876$ for
\typed{}. On the research stocks the same nominations improve slightly with
budget ($0.0923$ to $0.0935$ for \free{}, $0.0922$ to $0.0945$ for
\typed{}), as does their development gain ($0.018$ to $0.023$ in both arms).
The additional search fits the research stocks, and over the same range the
\typed{} nominations move from ridge to trees (Table~\ref{tab:profile}); the
two coincide, and we did not test whether one causes the other.

\paragraph{Nor does a confirmation gate.}
The gate promoted 6 of 8 \free{} and 7 of 8 \typed{} nominations at the full
budget, and 5 and 4 at each lower checkpoint. Its effect on the final policy
is small and not positive: $-0.0007$ and $+0.0001$ IC on new stocks. Most
rejections came from the rule that ICIR must not fall. All three
pre-declared single-family references also failed the gate, including the
order-flow model that later scored highest on new stocks. With 63
confirmation days the gate cannot resolve differences of a few thousandths of
IC; at this effect size it protects against little while using about a fifth
of the available days.

\subsection{Three Earlier Rounds}
\label{sec:rounds}

\begin{table*}[t]
\centering
\small
\setlength{\tabcolsep}{4pt}
\begin{tabular}{@{}cp{2.9cm}p{2.5cm}p{3.1cm}p{4.3cm}p{2.7cm}@{}}
\toprule
Round & Task and data & Arms, runs, budget & Process: cost with the API & Outcome: API against free-form & Against fixed baseline \\
\midrule
1 & Minute features, 5 stocks, 2026 & 2 arms $\times$ 3 runs, 18 attempts & 32\% fewer tokens; 16 against 12 valid & no difference resolved & neither arm improved it \\
2 & 10-s price forecasting, 1 stock, 2025 & 3 arms $\times$ 10 runs, 400k & 101 against 80 distinct programs per million tokens & error reduction 23.0\% against 20.6\%; difference $[-1.2,+8.8]$ points & both beat persistence \\
3 & 10-s return ranking, 4+2 stocks, 2026 & 3 arms $\times$ 5 runs, 80k & 62\% fewer tokens per rank cluster & new-stock IC .0777 against .0776; $[-.0090,+.0088]$ & fixed ridge (.0811) above every arm \\
4 & 10-s return ranking, 8+2+4 stocks, 2023--24 & 2 arms $\times$ 8 runs, 180k & 10\% fewer tokens per rank cluster; 62\% less CPU & new-stock IC .0877 against .0843; $[-.0023,+.0102]$ & one fixed reference (.0886) above both arms \\
\bottomrule
\end{tabular}
\caption{The four rounds. Stocks and periods are disjoint across rounds.
Round 4 is the confirmatory study reported above. Round 1 compared free-form
Python with Python plus an optional API; round 2 added an API-only arm (the
figures shown); round 3 compared free-form Python with two API-only arms, one
on fixed columns and one with the expression language (shown); round 4 used
free-form Python and the expression-language API.}
\label{tab:rounds}
\end{table*}

The confirmatory round was designed after three exploratory rounds, each on
stocks and dates the others did not use (Table~\ref{tab:rounds}). They agree
with it on the measures they share: the API arm was cheaper per valid or
distinct candidate in every round; the quality difference was small, mostly
in the API arm's favour, and never excluded zero; and a fixed baseline was
hard to beat out of sample. They also shaped
the protocol. Round 2 showed that eight of ten free-form winners used
components the API then could not express, which led to the expression
language of rounds 3 and 4. Round 3 showed that a fixed ridge outperformed
all agent arms on unseen stocks, which led to the fixed ablation table and the
confirmation stage of round 4. Because the design was adapted between rounds,
only round 4 is confirmatory.

\section{Discussion}
\label{sec:discussion}

\paragraph{Why mine through a typed record?} Our evidence supports four
reasons and rules out two.
\emph{It has no detected cost.} No round resolved a loss of out-of-sample
quality, though none could exclude a small one, and QBX used
62\% less compute.
\emph{It removes a class of error instead of detecting it.} A prediction
that depends on other rows of its batch breaks the task contract and can
carry information across rows. The free-form arm
produced 37 such candidates and three nominated models that passed the check
on development and failed it on new inputs; a QBX specification cannot
express one.
\emph{It makes results checkable.} Every QBX nomination replays, and what
was tried can be read without running it.
\emph{It separates methods that an outcome score cannot.} With eight runs per
arm the IC difference between the interfaces is inside the noise, while
their cost, validity, failure and replay records differ plainly. The same
benchmark shows that two common remedies, more budget and a confirmation
gate, added nothing here.
It does not find better signals, and it does not prevent overfitting to the
research universe: the gap between development gain and unseen-stock gain is
as wide in the QBX arm as in the free-form arm. What it does is make that
overfitting measurable and show where the search concentrates while gains
stop transferring, here on tree models that the development score favours.
That is a diagnostic, not a cause: repeated use of the development set,
selection noise, model complexity and differences between the research and
unseen stocks are competing explanations that we did not separate.

\paragraph{Is the vocabulary enough?} Not by construction, and the evidence
is mixed. A closed vocabulary excludes programs by design. After round 2,
where eight of ten free-form winners used components the API could not
express, we added the expression language; in round 4 the validator still
rejected 55 specifications, 21 of them for exceeding the size limit of a
feature program. The QBX compiler paper reports the cost
directly on daily panels \citep{bai2026qbx}: 13\% to 26\% of formulas from
external corpora fall outside its dialect, books built by typed search alone
trail books of LLM proposals (test rank ICIR $0.24$ to $0.28$ against $0.32$
to $0.34$, effective breadth $1.0$ to $1.9$ against $4.7$ to $9.4$), and a hybrid of
LLM breadth and typed depth is best ($+0.036$ to $+0.038$). It also notes
that no census of what the vocabulary can represent exists. Our round 4
detects no quality cost of the vocabulary on this task; it does not show the
vocabulary is sufficient elsewhere.

\paragraph{What the extra dimensions changed.} Scored on outcome alone, with
the usual test on the research stocks in a later period, these runs read as a
win for agents ($+0.012$ IC over the baseline) and a small lead for one
interface. Stock transfer showed that the gain stays with the stocks the
search saw. The non-adaptive table showed that a one-line change reaches the
same new-stock score. Rank clusters removed most of the apparent throughput
advantage. The search profile showed that more budget changed the kind of
model selected, not the quality that transfers.

\paragraph{Why cheaper search has not become better signals.} A saving in
cost turns into quality only if the extra search finds signals that hold up.
Here the agent is steered by a development score on the research stocks, and
that score overstates what transfers: four times the tokens raised
development and same-stock scores, moved nominations to trees and left
new-stock scores flat. The same drift to trees appeared in round 3. We expect the next gain
from the harness to come from its feedback more than from its action
interface: giving the agent a searchable memory of its past attempts in
place of the six most recent outcomes, telling it when a proposal repeats an
earlier ranking, and scoring development on held-out stocks as well as
held-out days. Both are
cheap to add when every candidate is already a stored, comparable object.

\paragraph{The record as training data.} The logs pair every proposal with
its content, its cost and its development, confirmation and test outcomes.
Before such logs are used to tune an agent, the reward needs care: here the
development gain overstated the new-stock gain by a factor of six or more,
and the gate decision carried almost no information about the final outcome.

\section{Limitations}

\emph{One model and one market.} All runs use one LLM with reasoning mode
off; the interface effect may differ for weaker or stronger models. The data
are fourteen large A-share stocks over fifteen months, chosen by hand among
names that traded throughout (a survivorship bias). Stock transfer is
measured on four unseen stocks, and all runs share one market sample.

\emph{Ranking, not trading.} Rank IC over a 30-second return ignores spread,
fees, queue position and impact, which dominate at this frequency. Nothing
here shows a tradable strategy.

\emph{Model memory.} We assume the test period (late 2024) precedes the LLM's
training cutoff. The
agent never sees prices, tickers or dates, and its output is a program fitted
on training rows, so the channel for memorized outcomes is narrow; but it
knows the published literature on order-flow signals, and we did not measure
what that knowledge contributes.

\emph{Alternatives not tested.} QBX is one way to obtain a
readable record, not shown to be the best. A free-form harness that made the
agent declare its model and inputs, or an LLM pass that labels each program,
would narrow the gap in what can be read; neither label is checked against
what the program executes. We did not run a free-form arm with a prediction
cache, a QBX arm without the store, a memory of past attempts in either
arm, a random or Bayesian search over the same API (which would show what
the LLM adds inside the typed space), or a nonlinear fixed reference; all
twelve references are ridge models, while most final nominations are trees.
The search profile uses model families only. Sensitivity to the 0.995
clustering threshold and to the five-day bootstrap block was not measured.

\emph{Engineering asymmetry.} The first launch of the \free{} arm mis-parsed a
wrapped parameter object, causing 455 spurious failures. We fixed the parser
and reran all eight \free{} runs before any confirmation or test score had
been read; the original 1,107 attempts are archived and excluded. The rerun
kept the model version (same provider fingerprint), sampling settings, run
indices, data and referee; the \free{} prompt gained two sentences on the
parameter format. Provider calls take no seed, so runs are paired by index
only. The \typed{} arm kept its original runs.

\emph{Adaptive design.} Only the last of four rounds is confirmatory, and
its design was informed by earlier data from the same market.

\emph{Power.} Eight runs per arm and 59 test days leave wide intervals. A
difference of $0.003$ IC between the interfaces is compatible with the data.

\emph{Availability.} The market data are licensed and cannot be released. The
artefact consists of the protocol, prompts, every specification and program,
per-candidate receipts, hashes of inputs and predictions, and the analysis
code (Appendix~\ref{app:artefact}). The outcome results cannot be reproduced
without the data; a runnable version on public or synthetic data does not
yet exist.

\section{Conclusion}

Should LLM agents mine alpha through a typed, recorded interface such as
QBX? Our
evidence says yes, for reasons of evidence more than of alpha. The QBX arm
found signals of statistically indistinguishable out-of-sample quality for
less compute; it could
not produce the row-dependent predictions that the free-form arm did; every
model it nominated replayed; and its record gave process and integrity
measures that told the two arms apart where IC, at a realistic number of
runs, could not. It did not find better signals, and it did not stop the
search from overfitting its research universe. It showed that overfitting,
and where the search went as it happened: toward the tree models that the
development score favours, with no gain on unseen stocks. The protocol should
carry over: record candidates in a readable form, charge every attempt,
freeze before opening, score a fixed table beside the agent, and test on
unseen assets.

\bibliography{references}

\clearpage
\appendix

\section{Bias Checklist}
\label{app:checklist}

\citet{kong2026bias} ask authors to attach a completed structural-validity
checklist. Table~\ref{tab:checklist} gives our answers under the five biases
they name. The item wording is our paraphrase of their requirements. Under
their rule, one failed item limits a result to a proof-of-concept reading; we
accept that reading for everything said about signal quality.

\begin{table*}[t]
\centering
\small
\begin{tabular}{@{}p{2.6cm}p{1.4cm}p{12.2cm}@{}}
\toprule
Bias & Status & Basis \\
\midrule
Look-ahead, data & Pass & Features use observations at or before the decision time; the label starts ten seconds later; label intervals do not overlap; rolling quantities reset at session breaks. Training, development, confirmation and test are consecutive periods. Confirmation and test labels were held by the referee and opened once, after nominations and then confirmation decisions were frozen and hashed. \\
Look-ahead, model memory & Partial & The test period (late 2024) is assumed to precede the LLM's training cutoff. The agent sees feature names and aggregate development metrics only; rows carry no stock or time identifier; its output is a program or specification fitted on training rows. We did not test an open model with a known earlier cutoff. \\
Look-ahead, retrieval & N/A & The agent has no retrieval or browsing tool. \\
Survivorship & Fail & Fourteen large stocks chosen by hand among names listed throughout the period. No delisted or suspended names. Claims are restricted to these stocks. \\
Narrative & N/A & Agents state a one-line hypothesis per batch; it is logged and not scored. No claim rests on generated explanations. \\
Objective & Fail & The scored quantity is rank IC, a proxy. No portfolio is formed and no economic objective is evaluated. \\
Cost & Fail & No spread, fee, impact, queue or latency model beyond the ten-second delay built into the label. Results are before costs. \\
Selection (added) & Pass & All 2,086 candidates are logged with cost. One nomination per run and budget, frozen before confirmation; no second nomination; three budget points corrected for in the confirmation bootstrap; twelve fixed references scored on the same samples; primary endpoint fixed before the runs. Three earlier rounds are disclosed. \\
\bottomrule
\end{tabular}
\caption{Completed checklist. ``Selection'' is not among the five biases of
\citet{kong2026bias}; we add it because adaptive search is the object of
study.}
\label{tab:checklist}
\end{table*}

\section{Prompts}
\label{app:prompts}

Both arms receive the same task description, feature vocabulary, development
scores of the twelve fixed references and the instruction: ``Improve on the
frozen fixed14 ridge baseline. [\ldots] Prefer different hypotheses with
consistent positive gains. Use the supplied matched ridge ablations as
starting evidence, and consider simpler additions or shrinkage before a larger
model. The independent confirmation and final test will occur after every
budget nomination is frozen. Neither stage is available to this
conversation.'' The task description states: ``Rows have no symbol or time
identifier in the model input and cannot use later rows.''

The \free{} section reads, in part: ``Define fit(X, y, columns, params,
seed). [\ldots] All preprocessing is trained on training rows; prediction
must be row-independent, deterministic and serializable. No extra research
scaffold is supplied. [\ldots] You may define and reuse any model or feature
code.''

The \typed{} section reads, in part: ``QBX validates each spec, fits
one model on training rows, stores immutable evidence and returns
exact-composition cache hits. [\ldots] Models ridge, gbdt, residual (ridge
plus shrunk GBDT of training residuals), formula (one scalar scoring
expression, no fit). A feature can be a name, a bundle, or an expression
[operator, arg, \ldots]. [\ldots] No user code.''

Full prompts are part of the artefact.

\section{Fixed References}
\label{app:fixed}

\begin{table}[h]
\centering
\small
\setlength{\tabcolsep}{3pt}
\begin{tabular}{@{}lcccc@{}}
\toprule
Specification & Dev. & Same & New & New ICIR \\
\midrule
\ridge{} (14 columns) & .0942 & .0803 & .0841 & 2.09 \\
\quad + direction & .1023 & .0823 & .0782 & 1.75 \\
\quad + depth & .0948 & .0815 & .0853 & 2.17 \\
\quad + OFI & .1048 & .0870 & .0886 & 2.22 \\
\midrule
Core (10 columns) & .0678 & .0579 & .0517 & 1.42 \\
\quad + direction & .0980 & .0765 & .0683 & 1.47 \\
\quad + depth & .0732 & .0673 & .0675 & 1.91 \\
\quad + OFI & .0950 & .0756 & .0721 & 1.94 \\
\quad + direction + depth & .1030 & .0835 & .0794 & 1.81 \\
\quad + direction + OFI & .1071 & .0844 & .0789 & 1.73 \\
\quad + depth + OFI & .0976 & .0801 & .0782 & 2.17 \\
\quad + all three & .1108 & .0890 & .0860 & 1.95 \\
\bottomrule
\end{tabular}
\caption{Rank IC of the twelve fixed references on development and on the two
test samples. All are ridge regressions fitted on training rows only.}
\label{tab:fixed}
\end{table}

Table~\ref{tab:fixed} lists all twelve. Averaged over the four settings of
the other two families, adding a family raises new-stock IC by $0.0108$
(trade direction), $0.0101$ (depth) and $0.0121$ (order-flow imbalance). None
of the three single-family additions to \ridge{} passed the confirmation
rule.

\section{Per-Run and Per-Stock Results}
\label{app:perrun}

\begin{table}[h]
\centering
\small
\setlength{\tabcolsep}{3.5pt}
\begin{tabular}{@{}lcccccccc@{}}
\toprule
Run & 0 & 1 & 2 & 3 & 4 & 5 & 6 & 7 \\
\midrule
\multicolumn{9}{@{}l}{\emph{New stocks}} \\
\free{} & .0895 & .0741 & .0841 & .0841 & .0807 & .0909 & .0796 & .0910 \\
\typed{} & .0863 & .0922 & .0856 & .0841 & .0896 & .0907 & .0880 & .0854 \\
\multicolumn{9}{@{}l}{\emph{Same stocks}} \\
\free{} & .0942 & .0932 & .0803 & .0803 & .0947 & .0974 & .0970 & .0996 \\
\typed{} & .0946 & .0964 & .0950 & .0803 & .0956 & .0960 & .0939 & .0943 \\
\multicolumn{9}{@{}l}{\emph{Rank clusters found}} \\
\free{} & 16 & 25 & 26 & 10 & 42 & 43 & 30 & 29 \\
\typed{} & 23 & 21 & 39 & 26 & 50 & 39 & 7 & 41 \\
\bottomrule
\end{tabular}
\caption{Final-policy IC at 180,000 weighted tokens and rank clusters, by
run. A value of .0841 (new) or .0803 (same) is the baseline, used after a
rejection or a prediction failure.}
\label{tab:perrun}
\end{table}

\begin{table}[h]
\centering
\small
\begin{tabular}{@{}lrr@{}}
\toprule
New stock & \free{} & \typed{} \\
\midrule
002230.SZ & $+.0048$ & $+.0100$ \\
300059.SZ & $-.0076$ & $+.0012$ \\
600809.SH & $+.0088$ & $+.0136$ \\
601088.SH & $-.0059$ & $-.0102$ \\
\bottomrule
\end{tabular}
\caption{IC gain over \ridge{} on each new stock, averaged over runs.}
\label{tab:perstock}
\end{table}

Confirmation outcomes by budget were: \free{} 5, 5 and 6 of 8 promoted at
45,000, 90,000 and 180,000 weighted tokens; \typed{} 4, 4 and 7 of 8. Of the
17 rejections across the three budgets, 14 cite the ICIR rule alone or with
others, two are prediction failures, and one fails the cohort and bootstrap
rules only.

\section{Cost Decomposition and Repeats}
\label{app:cost}

\begin{table}[h]
\centering
\small
\begin{tabular}{@{}lrr@{}}
\toprule
CPU-seconds, eight runs & \free{} & \typed{} \\
\midrule
First fit of a distinct prediction & 1,071 & 774 \\
Refit of a repeated prediction & 772 & 4 \\
Candidates that failed & 525 & 0 \\
Loading and scoring, per batch & 587 & 330 \\
\midrule
Total charged & 2,954 & 1,108 \\
\midrule
Repeated predictions (count) & 356 & 410 \\
\quad answered from the store & 0 & 409 \\
\quad original fit cost of those & -- & 340 \\
CPU-s per distinct prediction & 2.4 & 1.1 \\
\bottomrule
\end{tabular}
\caption{Where the CPU went. A repeated prediction is a valid candidate
whose development predictions equal those of an earlier candidate in the same
run. Rows may not sum exactly because of rounding.}
\label{tab:costsplit}
\end{table}

Table~\ref{tab:costsplit} splits the charged CPU of
Table~\ref{tab:cost}. Had the 409 store hits been refitted at their original
cost, the \typed{} total would be about 1,448 CPU-seconds, 51\% below
\free{}. Had \free{} been spared every repeated prediction, its total would
be 2,182, and \typed{} would be 49\% below it; that bound is generous,
because two programs with equal predictions cannot in general be recognised
without running both. The remaining difference is the 525 CPU-seconds
\free{} spent on candidates that failed during or after a fit, where every
\typed{} failure stopped before any fit, and the cost of a first fit, which
reflects standard model implementations and a mix that is two-thirds ridge.
We did not run arms that vary these factors one at a time. Both arms were
shown only their six most recent outcomes and their best candidate, which
is one reason both repeat: 356 of 795 valid \free{} candidates (45\%) and
410 of 1,105 valid \typed{} candidates (37\%).

\section{Artefact}
\label{app:artefact}

The archive holds the frozen protocol; the system prompts; all 328 model
calls with token usage; all 2,086 candidate requests with settings, status,
CPU time and development-prediction hash; the 36 nominated artefacts; the
nomination and confirmation locks with their hashes; per-run budget
checkpoints; the confirmation decisions; the replay audit; the analysis plan
and code with hashes saved before scoring; and a manifest of 16,134 files. A
verification script checks that code, data and candidate hashes match the
frozen manifest and that confirmation was opened before the test. The archive
also holds the excluded first launch of the \free{} arm. Raw market data and
fitted Python objects stay on the licensed host.

\end{document}